\documentclass[reprint,aps,prb]{revtex4-2}
\usepackage{graphicx}
\usepackage{amsmath,amssymb}
\usepackage[T1]{fontenc}
\usepackage{xcolor}

\usepackage{amsfonts} % needed for bold Greek, Fraktur, and blackboard bold
\usepackage{graphicx} % needed for figures
\usepackage{braket}

\begin{document}

%%%%%%%%%%%%%%%%%%%%%%%%%%%%%%%%%%%%%%%%%%%%%%%%%%%%%%%%%%%%%%%%%%%%%
\title{Spin-Driven Polarization Encoding for Quantum Communication by Four-Wave Mixing in CdSe Quantum Dots} %Title of paper

\author{Shuyue Feng}
\altaffiliation{Equal contributions.}
\affiliation{Department of Chemistry, University of North Carolina at Chapel Hill, Chapel Hill, NC 27599, USA}

\author{Zijian Gan}
\altaffiliation{Equal contributions.}
\affiliation{Department of Chemistry, University of North Carolina at Chapel Hill, Chapel Hill, NC 27599, USA}

\author{Andrew M. Moran}
\email{ammoran@unc.edu}
\affiliation{Department of Chemistry, University of North Carolina at Chapel Hill, Chapel Hill, NC 27599, USA}

%%%%%%%%%%%%%%%%%%%%%%%%%%%%%%%%%%%%%%%%%%%%%%%%%%%%%%%%%%%%%%%%%%%%%
\begin{abstract}
Quantum communication protocols are commonly implemented using attenuated laser pulses whose polarization states are prepared through external optical modulation. Here, we demonstrate that colloidal CdSe quantum dots can serve as a material-intrinsic source of polarization-encoded photons whose ellipticities emerge directly from exciton spin dynamics governing the nonlinear optical response. Circularly polarized laser pulses prepare a nonequilibrium population distribution among the exciton fine-structure states, while spin relaxation drives an elliptical-to-linear transformation of the four-wave-mixing signal-field polarization on the 70 fs timescale. The progressive evolution of the signal polarization with the pump--probe delay provides the basis for information encoding. Reconstructed transient grating signal fields are converted into Stokes vectors and represented on the Poincar\'e sphere to predict the distinguishability of the polarization states and corresponding bit-error probability upon detection. Photon-resolved transient grating measurements conducted in the weak coherent-state regime provide sufficient resolution to discriminate the encoded states, enabling proof-of-principle transmission of a 21-bit ASCII message using approximately 20 detected photons per decoded bit. The ability to predict and experimentally determine this quantity facilitates comparisons of the polarization-encoding performance of different electronic resonances and semiconductor materials within a common communication framework. These results demonstrate that nonlinear optical interactions provide a general route to spin-driven semiconductor light sources and motivate closer integration of nonlinear spectroscopy and quantum information science.
\end{abstract}

\maketitle

\section{Introduction}

Quantum communication protocols commonly employ attenuated laser pulses whose polarization states are prepared using optical elements such as wave plates and electro-optic modulators \cite{gisinQuantumCryptography2002,bennettQuantumCryptographyPublic2014,xuSecureQuantumKey2020}. Consequently, information encoding is imposed externally and is largely independent of the electronic structure and excited-state dynamics within the gain medium. Recently, we demonstrated that the nonlinear optical response of a two-dimensional organic--inorganic hybrid perovskite (2D-OIHP) can serve as a material-intrinsic source of polarization-encoded signal photons whose ellipticities are governed directly by exciton spin relaxation \cite{fengNonlinearOpticalQuantum2026,ganPoincareSphere2026}. The potential of this encoding mechanism for quantum communication was demonstrated through proof-of-principle transmission of an ASCII message using four-wave-mixing signal photons \cite{fengNonlinearOpticalQuantum2026}. Although the emitted fields are coherent, attenuation to mean photon numbers near unity places them in the weak coherent-state regime employed in established quantum communication protocols \cite{loDecoyStateQuantum2005,wangBeatingPhotonNumberSplittingAttack2005,scaraniSecurityPracticalQuantum2009}. In this regime, the finite number of photons within each signal pulse limits the precision with which its polarization state can be determined, and measurements by an intervening observer can produce detectable disturbances in the received signal \cite{curtyInterceptresendAttacksBennettBrassard2005,ganPoincareSphere2026}. An important next step is to explore the generality of this nonlinear optical approach among nanoscale semiconductors that develop macroscopic spin polarizations following optical excitation \cite{kimExcitonFineStructure2009,wuSpinDynamicsSemiconductors2010,maiManyBodyEffectsValleytronics2014,glazovSpinValleyDynamics2015,bourelleOpticalControlExciton2022,haqueSpinEffectsMetal2025}.

Here, we investigate spin-driven evolution of the four-wave-mixing signal-field polarization in colloidal CdSe quantum dots and assess its potential for optical information encoding. Signatures of sub-100-fs spin relaxation are characterized using transient absorption and transient grating spectroscopy, while interferometric reconstruction of the signal fields determines how the polarization varies across the single-exciton and biexciton resonances. The strongest changes in the signal ellipticity occur near a biexciton resonance associated with nominally antiparallel exciton spins, providing the greatest diversity of states for bit discrimination. The reconstructed signal field is analyzed using a recently developed Stokes-vector framework to predict the polarization-state resolution and bit-error probability as functions of the number of detected photons \cite{ganPoincareSphere2026}. These predictions are evaluated experimentally using a transient grating configuration in which signal photons with controllable ellipticities are generated for a model quantum communication experiment \cite{fengNonlinearOpticalQuantum2026}. Transmission of a 21-bit ASCII message is demonstrated in the weak coherent-state regime using $\sim$20 detected photons per decoded bit. Determination of this photon-number requirement enables direct comparison of the polarization-encoding performance of CdSe quantum dots and 2D-OIHP light sources despite substantial differences in their exciton electronic structures and nonlinear optical responses.

\begin{figure}[ht]
    \centering
    \includegraphics[width=1.0\linewidth]{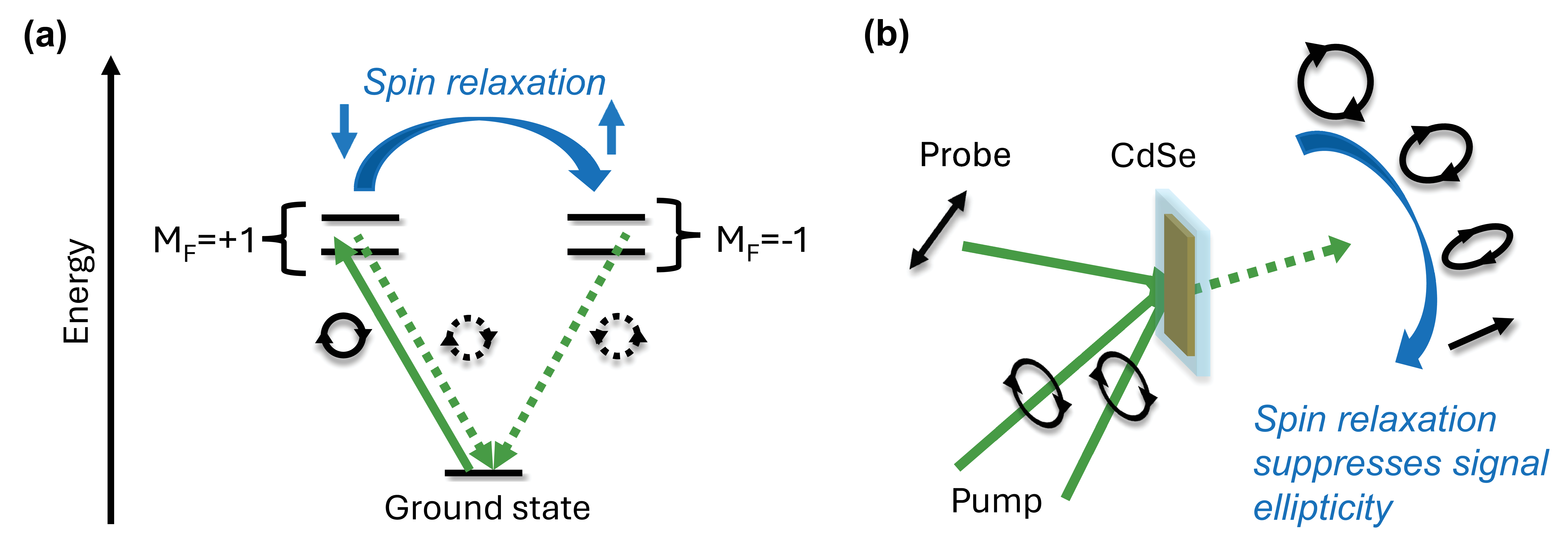}
\caption{(a) Circularly polarized excitation creates a transient population imbalance between the two bright exciton manifolds of CdSe quantum dots that is subsequently redistributed by spin relaxation during the delay between pump and probe pulses. Solid and dashed arrows represent the pump and probe interactions, while the optical transitions associated with the $M_F=\pm1$ bright exciton states couple to opposite circular polarizations. Energy spacings are not to scale, and the fine-structure splittings are exaggerated for clarity. (b) Schematic of the transient grating beam geometry illustrating the suppression of the signal-field ellipticity induced by spin relaxation.}
\label{fig:intro}
\end{figure}

As illustrated schematically in Fig.~\ref{fig:intro}(a), the bright exciton states of CdSe quantum dots most relevant to the present work are grouped into two pairs with quantum numbers $M_F=+1$ and $M_F=-1$, corresponding to right- and left-circularly polarized optical transitions, respectively \cite{xiaElectronicStructuresZerodimensional1989,efrosLuminescencePolarizationCdSe1992,efrosBandedgeExcitonQuantum1996}. Notably, the band-edge exciton fine structure also includes four additional states ($M_F=0,\pm 2$), none of which contributes directly to the optical preparation of the macroscopic spin polarization because their transitions are either electric-dipole forbidden or linearly polarized. The energy separation between the upper and lower states within each bright exciton manifold is substantially smaller than the $\sim$100~meV bandwidths of the laser pulses used in the present experiments. Consequently, circularly polarized excitation populates both the upper and lower bright exciton states, creating an orientation-dependent population imbalance between the $M_F=+1$ and $M_F=-1$ manifolds. The resulting macroscopic spin polarization subsequently decays through spin-flip transitions on a sub-100-fs timescale. Nonlinear optical measurements employing polarization-dependent coupling to the bright exciton manifolds provide a means of characterizing these dynamics \cite{scholesSelectionRulesProbing2004,scholesExcitonSpinRelaxation2006}. 

The four-wave-mixing geometry illustrated in Fig.~\ref{fig:intro}(b) maps population equilibration within the exciton fine structure onto the polarization of the emitted signal field. With this pulse configuration, we have demonstrated that spin relaxation drives the signal-field polarization from an elliptical to linear state in 2D-OIHP systems \cite{fengNonlinearOpticalSignatures2025}. In CdSe quantum dots, relaxation of the population imbalance between the two bright exciton manifolds is expected to produce a similar evolution of the signal-field polarization based on established theoretical treatments of rotationally averaged nonlinear optical response tensors \cite{andrewsThreedimensionalRotationalAverages1977}. Below, we experimentally establish this polarization effect in CdSe quantum dots and exploit its temporal dependence to encode bits through selection of the delay time in our model quantum communication experiment inspired by foundational quantum communication protocols. Implementation of this scheme in the weak coherent-state regime allows the intrinsic polarization-encoding capacity of the material to be quantified in terms of the number of detected photons per decoded bit. Determination of this material-dependent figure of merit motivates our approach, while advancing a particular quantum key distribution protocol is beyond the scope of the present work.

\section{Experimental Methods}

\subsection{Materials}

\begin{figure}[ht]
    \centering
    \includegraphics[width=0.95\linewidth]{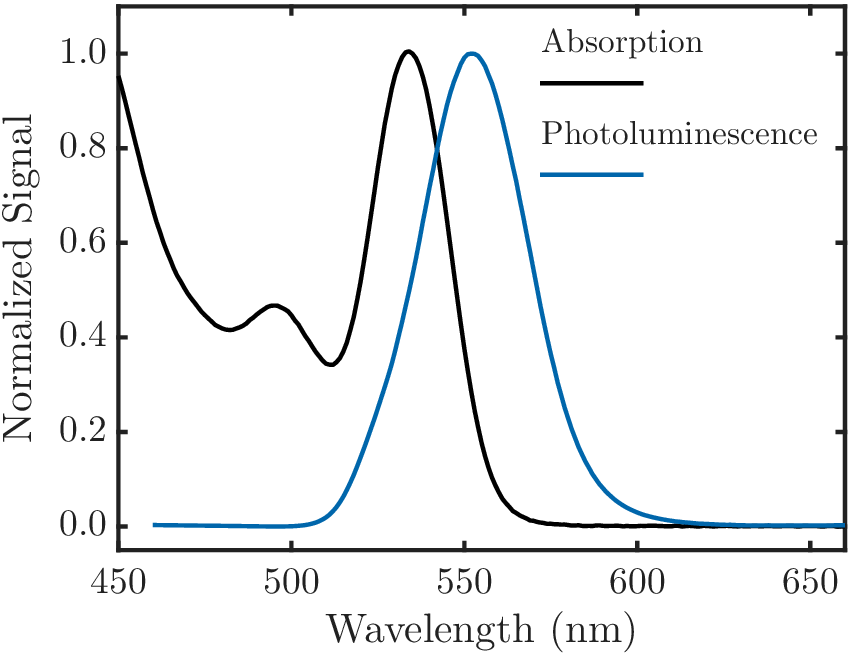}
\caption{Normalized absorption and steady-state photoluminescence spectra of the colloidal CdSe quantum dots used in this work. The absorption spectrum exhibits an exciton resonance at 534~nm, while the photoluminescence spectrum peaks at 552~nm.}
\label{fig:abs_pl}
\end{figure}

CdSe quantum dots (NNCrystal US Corporation, CSE540-100) capped with octadecylamine (ODA) ligands were purchased as a 5~mg/mL solution in toluene. Transmission electron microscopy (TEM) was performed using a Talos F200X microscope. Analysis of the TEM images with ImageJ yielded an average particle diameter of $2.5 \pm 0.4$~nm (see Supplementary Material). The absorption and steady-state photoluminescence spectra shown in Fig.~\ref{fig:abs_pl} were measured using Cary 50 Bio UV--Vis and Edinburgh FLS920 instruments, respectively. The absorption spectrum exhibits an exciton resonance at 534~nm with an absorbance of $\sim$0.8 over a 1~mm optical path length, while the photoluminescence spectrum has an emission maximum at 552~nm under 400~nm excitation. 

To enhance the nonlinear optical signal, the quantum-dot concentration was increased by partially evaporating the toluene solvent under a flow of nitrogen for 20~min. The resulting fourfold increase in concentration yielded an absorbance of $\sim$0.6 at 534~nm with the 0.2~mm optical path length employed in the femtosecond spectroscopy experiments.

\subsection{Femtosecond Spectroscopies}

Transient grating and transient absorption measurements were performed using a Coherent Libra titanium--sapphire laser system that produced 50~fs pulses centered at 800~nm with a pulse energy of 3.5~mJ at a repetition rate of 1~kHz. A visible continuum was generated by focusing 1.8~mJ of the fundamental output into a 4~m argon-filled cell operated at an absolute pressure of 1.5--2.0~atm. The resulting broadband pulses were routed through a fused-silica prism compressor with a 30~cm separation between the prism tips, where the 520--580~nm region was selected using a slit positioned within the spatially dispersed beam. Residual dispersion was compensated using a chirped-mirror compressor imparting a total group-delay dispersion of $-880~\mathrm{fs^2}$ (Layertec). This configuration yielded an instrument response function with a full width at half maximum of 20~fs at the sample position.

Diffractive optics facilitate the generation of phase-stable beam geometries for transient grating spectroscopy \cite{goodnoUltrafastHeterodynedetectedTransientgrating1998,maznevOpticalHeterodyneDetection1998,goodnoDiffractiveOpticsBasedHeterodyneDetected1999,xuHeterodyneDetectedTransient2001}. The interferometer used for the present measurements has been described previously \cite{fengNonlinearOpticalSignatures2025,ganMotionalNarrowingSpin2025,fengNonlinearOpticalQuantum2026}. Briefly, the pump and probe pulses were separated using a beam splitter, and their relative delay time $T$ was controlled with a retroreflector mounted on a translation stage. The two beams were focused onto a diffractive optic to generate a square beam pattern from the $\pm1$ diffraction orders and relayed to the sample using spherical mirrors, resulting in a beam crossing angle of 2.4$^\circ$. The coherence time delay between the first two pulses $\tau$ was fixed at zero for all experiments so that the signal-field polarization evolved exclusively as a function of the population time. The two pump pulses were prepared with circular polarizations, whereas the probe pulse was vertically polarized. The horizontal and vertical polarization components of the collinear local oscillator and signal beams were separated using a calcite beam displacer and directed into a home-built Czerny--Turner spectrograph, where vertically displaced interferograms were recorded with a CMOS camera. A Fourier-transform filtering procedure was used to extract the absorptive and dispersive components of the signal fields \cite{gallagherHeterodyneDetectionComplete1998,hyblTwodimensionalFourierTransform2001} with independently measured transient absorption spectra serving as a phase reference \cite{ganMotionalNarrowingSpin2025}.

Transient absorption experiments employed the same 540~nm pump pulses described above; however, the 480--780~nm continuum probe was generated in a sapphire window. Signals were detected using a CMOS array detector synchronized to the 1~kHz repetition rate of the laser system. The data were averaged over 15 scans of the delay line, and a total of 12,000 pump-induced transmission differences were collected at each delay point. To facilitate direct comparison of the signal amplitudes, measurements for the same- and opposite-circular polarization configurations of the pump and probe pulses were interleaved throughout data acquisition. Probe pulse chirp was numerically corrected using the self-modulation response of a fused silica window as a reference.

In all experiments, the laser pulses were focused to a 300~$\mu$m (FWHM) spot diameter with fluences of 10--15~$\mu$J/cm$^{2}$ at the sample position. The 0.2 mm path-length cuvette containing the CdSe quantum dot solution was continuously rotated during data acquisition to minimize photodegradation. Under these conditions, no measurable changes in the signal intensity, spectral line shape, or polarization dynamics were observed during acquisition periods of 30--60~min.

\begin{figure}[ht]
    \centering
    \includegraphics[width=0.95\linewidth]{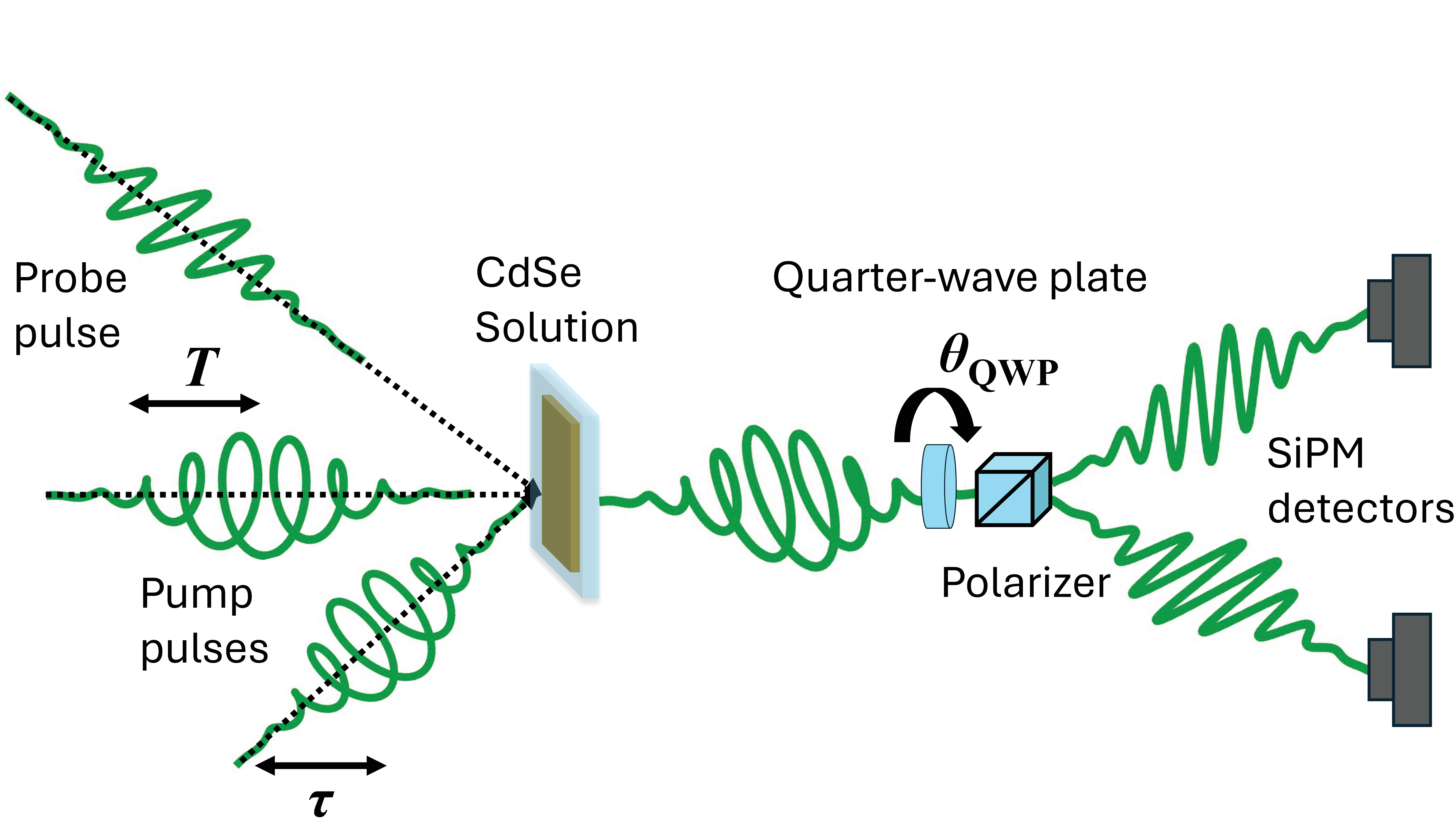}
\caption{The quantum communication experiment employs a nonlinear optical approach in which information is encoded directly through the polarization states of four-wave-mixing signal photons radiated by CdSe quantum dots. Absorption of circularly polarized pump pulses initiates exciton spin relaxation during the pump--probe delay time $T$, while the coherence time between the pump pulses $\tau$ is fixed at zero. The delay time $T$ and quarter-wave plate angle $\theta_{\rm QWP}$ are randomly toggled to generate four measurement conditions for subsequent basis reconciliation and communication analysis. The signal beam is attenuated to a mean photon number near unity for operation in the weak coherent-state regime. Although not shown schematically, the signal field is spectrally filtered using a 10-nm bandpass before photon-resolved detection to select light radiated within the 555--565~nm spectral region.}
\label{fig:experiment}
\end{figure}

\subsection{Photon-Resolved Communication Measurements}

The model quantum communication experiment was implemented using the same interferometer employed for transient grating spectroscopy, with the overall optical layout illustrated in Ref.~\cite{fengNonlinearOpticalQuantum2026}. In this operating mode, the signal was redirected using a flipper mirror into a photon-resolved detection path, where the beam was attenuated to a mean photon number per pulse near unity before passing through a quarter-wave plate mounted on a motorized rotation stage. The quarter-wave plate was alternated between two orientations in which the slow axis was either parallel to the vertically polarized probe pulse in the transient grating sequence ($\theta_{\rm QWP}=0^\circ$) or rotated by $45^\circ$. The beam was subsequently separated into horizontally and vertically polarized components using a polarizing beam splitter cube and detected with silicon photomultipliers capable of resolving discrete photoelectron-number levels (SiPMs, Thorlabs PDA40). Signals from the two detectors were simultaneously acquired using a digital oscilloscope with a sampling interval of 2~ns (Siglent SDS1202X-E). Bandpass filters centered at 560~nm with 10~nm bandwidths were placed in front of the detectors to select the spectral window, while an alignment disk with a 2~mm aperture was fastened to each SiPM housing to suppress stray light.

The SiPM output exhibits discrete pulse-height levels corresponding to integer multiples of the single-photoelectron response, enabling resolution of the number of detected photons \cite{fengNonlinearOpticalQuantum2026}. The photon numbers measured in the horizontal and vertical polarization channels were accumulated over successive laser shots, with the total number of detected photons, rather than the number of detection events, serving as the basis for the communication analysis. The manufacturer specifies a photon-detection efficiency of 30\%, an optical crosstalk probability of 1.5\%, and a typical dark-count rate of 35~kcps. The finite photon-detection efficiency affects the number of laser shots required to accumulate a given number of detected photons but does not introduce an uncertainty in the accumulated photon count itself. Optical crosstalk, which can produce an additional photoelectron response following a photon detection event, constitutes the dominant source of error in photon-number determination. Restricting the arrival time of the detected signal to a 20~ns temporal window limits the probability of a dark-count event to $\sim$0.07\% per detector per laser shot. With these parameters, the resulting systematic overestimate of the accumulated photon number is expected to be on the order of 1--2\% \cite{ganPoincareSphere2026}.

The model communication scheme adopts a basis reconciliation procedure inspired by foundational quantum communication protocols, in which the source (Alice) and receiver (Bob) independently and randomly select the state preparation and measurement conditions, respectively \cite{bennettQuantumCryptographyPublic2014}. As illustrated schematically in Fig.~\ref{fig:experiment}, the pump--probe delay time was randomly toggled between $T=0$ and $200~\mathrm{fs}$, while the quarter-wave plate angle was independently varied between $\theta_{\mathrm{QWP}}=0^\circ$ and $45^\circ$, with equal probabilities for the two settings of each parameter. These binary choices generated four possible measurement conditions, with the settings recorded together with the corresponding oscilloscope traces from the SiPM detectors. The photon-count data were subsequently sorted according to the pump--probe delay time and quarter-wave plate orientation to calculate the corresponding polarization contrasts used for bit discrimination. Following the basis reconciliation procedure, only the two matching preparation--measurement combinations were retained for communication analysis, whereas the remaining two combinations were discarded.

\section{Results and Discussion}

The nonlinear optical approach implemented in this work exploits the spin-relaxation processes that govern the signal-field polarization and ultimately determine the performance of polarization encoding. This connection is established by progressively linking ultrafast spin dynamics to the polarization of the emitted signal field, the distinguishability of the resulting polarization states, and the transmission of a 21-bit ASCII message. Although sub-picosecond spin relaxation has been reported in nanoscale CdSe materials \cite{scholesExcitonSpinRelaxation2006,kimExcitonFineStructure2009,huxterSpinRelaxationZinc2010,smithUltrafastElectronicDelocalization2011,maExcitonSpinRelaxation2012,geiregatThermodynamicEquilibriumExcitons2019,xiangElectronHoleSpin2020,florWavelengthDependentSpinExcitation2023}, the timescale of the observed dynamics depends on the particle size and may be influenced by interactions with the surrounding ligands \cite{tilluckVibronicExcitonsConical2021,jeffriesSurfaceLigandVibrations2026,wangQuantumDotLigand2026}. Accordingly, we first determine the spin-relaxation time and corresponding spectroscopic signatures for the present colloidal CdSe quantum dots. Reconstruction of the signal field radiated under our transient grating pulse configuration then enables evaluation of communication performance metrics. These predictions guide implementation of a photon-resolved communication experiment, whose results provide a test of the theoretical framework.

\subsection{Spectroscopic Signatures of Spin Relaxation}

\begin{figure*}[ht]
\centering
\includegraphics[width=0.85\linewidth]{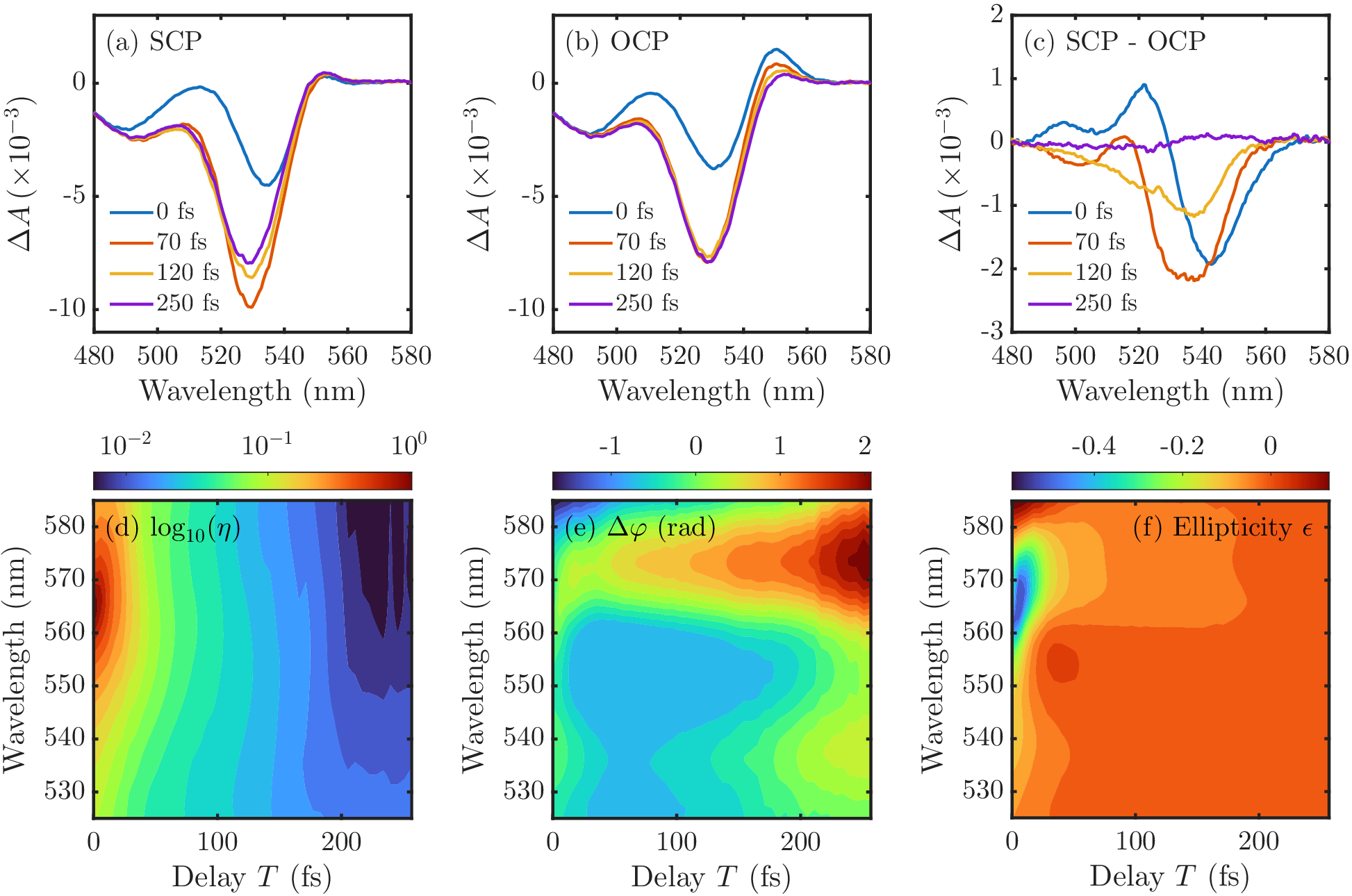}
\caption{Transient absorption and transient grating signatures of spin relaxation in colloidal CdSe quantum dots. (a) Same-circular polarization (SCP), (b) opposite-circular polarization (OCP), and (c) SCP$-$OCP transient absorption spectra. The SCP and OCP spectra converge as spin-flip transitions redistribute excited-state populations within the exciton fine structure. The transient grating signal field is characterized by (d) the logarithm of the horizontal-to-vertical amplitude ratio $\log_{10}(\eta)$, (e) the relative phase between field components $\Delta\varphi$, and (f) the signal-field ellipticity $\epsilon$. The same spin-relaxation processes responsible for the decreasing SCP$-$OCP transient absorption contrast also drive the evolution of the transient grating signal field from elliptical to linear polarization. 
}
\label{fig:ta_tg}
\end{figure*}

Transient absorption spectra acquired using the same- and opposite-circular pump and probe polarizations (SCP and OCP) are displayed in Figs.~\ref{fig:ta_tg}(a)--\ref{fig:ta_tg}(b). Prominent ground-state bleach resonances are observed near 490 and 530~nm under both polarization conditions, in agreement with the peaks in the steady-state absorption spectrum shown in Fig.~\ref{fig:abs_pl}. The excited-state absorption resonance near 550~nm exhibits a larger amplitude in the OCP configuration, indicating that the pump and probe couple more strongly to transition dipoles of opposite circular handedness. In CdSe nanoplatelets, similarly red-shifted excited-state absorption features have been attributed to biexciton states with singlet spin multiplicity \cite{geiregatThermodynamicEquilibriumExcitons2019,florWavelengthDependentSpinExcitation2023}, consistent with the enhanced OCP response associated with biexcitons formed from excitons with nominally antiparallel spins in 2D-OIHP quantum wells \cite{bourelleHowExcitonInteractions2020,fengNonlinearOpticalSignatures2025}. The difference between the SCP and OCP signals displayed in Fig.~\ref{fig:ta_tg}(c) reflects an imbalance in the populations of the bright exciton fine-structure manifolds depicted in Fig.~\ref{fig:intro}(a). As spin-flip transitions redistribute population between the $M_F=+1$ and $M_F=-1$ manifolds, the macroscopic spin polarization of the quantum-dot ensemble diminishes. Consequently, the difference between the SCP and OCP nonlinear responses decreases, causing the two signals to converge at longer delay times. Deconvolution of the instrument response function from the SCP--OCP difference signal yields a spin-relaxation time of $\sim$70~fs (see Supplementary Material). 

The spin dynamics established by transient absorption spectroscopy determine the polarization evolution of the four-wave-mixing signal field when the pump and probe pulses are circularly and linearly polarized, respectively. Because the CdSe quantum dots form an isotropic ensemble, rotational averaging of the nonlinear response tensor allows the transient grating signal field to be expressed as a linear combination of the fields radiated under SCP and OCP conditions \cite{andrewsThreedimensionalRotationalAverages1977,fengNonlinearOpticalSignatures2025,fengNonlinearOpticalQuantum2026}. In our approach, the two pump pulses are left-circularly polarized, while the probe pulse is vertically polarized, and the emitted signal field is separated into horizontal and vertical polarization components. The vertically polarized signal field associated with the LLVV tensor element is proportional to the sum of the four-wave-mixing fields radiated under SCP and OCP conditions,
\begin{equation}
\mathcal{E}_{LLVV}(T, \lambda)
=
\frac{1}{2}\,
\mathcal{E}_{\mathrm{SCP}}(T,\lambda)
+
\frac{1}{2}\,
\mathcal{E}_{\mathrm{OCP}}(T, \lambda).
\label{eq:E_LLVVl}
\end{equation}
Similarly, the horizontal polarization component represents the difference between SCP and OCP responses,
\begin{equation}
\mathcal{E}_{LLVH}(T, \lambda)
=
\frac{i}{2}\,
\mathcal{E}_{\mathrm{SCP}}(T, \lambda)
-
\frac{i}{2}\,
\mathcal{E}_{\mathrm{OCP}}(T, \lambda).
\label{eq:E_LLVH}
\end{equation}
The imaginary coefficients in Eq.~\eqref{eq:E_LLVH} introduce a $\pi/2$ phase shift in the horizontally polarized component, such that absorptive and dispersive line shapes are interchanged. Since the horizontal field is proportional to the difference between the SCP and OCP responses, spin relaxation reduces its magnitude as the populations of the $M_F=\pm1$ bright exciton manifolds approach equal values, thereby driving the four-wave-mixing signal field toward linear polarization.

The ratio of the horizontally and vertically polarized transient grating signal-field amplitudes is
\begin{equation}
\eta(T,\lambda)
=
\frac{|\mathcal{E}_H(T,\lambda)|}
     {|\mathcal{E}_V(T,\lambda)|},
\label{eq:field_ratio}
\end{equation}
where $\mathcal{E}_V \equiv \mathcal{E}_{LLVV}$ and $\mathcal{E}_H \equiv \mathcal{E}_{LLVH}$. As shown in Fig.~\ref{fig:ta_tg}(d), this ratio decays rapidly on the sub-100-fs timescale of spin relaxation, indicating a relative reduction in the horizontally polarized field amplitude. The relative phase between the horizontal and vertical signal-field components is computed using
\begin{equation}
\Delta\varphi(T,\lambda)
=
\arg\!\left(
\mathcal{E}_V(T,\lambda)
\mathcal{E}_H^{*}(T,\lambda)
\right).
\label{eq:phase_difference}
\end{equation}
Although Fig.~\ref{fig:ta_tg}(e) shows that $\Delta\varphi(T,\lambda)$ varies substantially with both the delay time and detection wavelength, the polarization evolution is dominated by the rapid decay of the horizontal field amplitude, driving the emitted field toward vertical linear polarization at longer delay times.

The polarization state is conveniently characterized by the ellipticity, which combines the relative amplitudes and phases of the horizontal and vertical field components into a single parameter. The ellipticity is given by
\begin{equation}
\epsilon(T,\lambda)
=
\tan\left[
\frac{1}{2}
\sin^{-1}\!\left(
\frac{
-2\,\mathrm{Im}
\!\left[
\mathcal{E}_H(T,\lambda)
\mathcal{E}_V^{*}(T,\lambda)
\right]
}{
|\mathcal{E}_H(T,\lambda)|^{2}
+
|\mathcal{E}_V(T,\lambda)|^{2}
}
\right)
\right],
\label{eq:ellipticity}
\end{equation}
where $\epsilon=0$ corresponds to linearly polarized light, while the limiting values of $\epsilon=-1$ and $\epsilon=+1$ correspond to left- and right-circular polarization, respectively. The ellipticity map displayed in Fig.~\ref{fig:ta_tg}(f) shows that the signal field initially exhibits a pronounced negative ellipticity, reaching a minimum value of $\epsilon\approx -0.6$ near 565~nm. This behavior resembles the optical response observed in 2D-OIHP systems, where the magnitude of the signal-field ellipticity is similarly enhanced near the low-energy biexciton resonance \cite{bourelleHowExcitonInteractions2020,fengNonlinearOpticalSignatures2025,ganMotionalNarrowingSpin2025}. As spin relaxation proceeds, the magnitude of the ellipticity decreases rapidly and becomes negligible across the full signal spectrum by $T\approx250$~fs, consistent with the evolution toward vertical polarization indicated by the field-amplitude ratio in Fig.~\ref{fig:ta_tg}(d).

\subsection{Communication Performance Metrics from Signal Field Reconstruction}
\label{sec:metrics}

To characterize the polarization states generated by the CdSe quantum dots, the emitted signal field is represented on the Poincar\'e sphere by a normalized Stokes vector $\mathbf{r}=(r_1,r_2,r_3)$. The $r_1$ component quantifies the intensity contrast between the horizontal and vertical signal-field components, while $r_2$ and $r_3$ describe the real and imaginary parts of their mutual coherence, respectively. Following the analysis developed in our previous work \cite{ganPoincareSphere2026}, the Stokes-vector components are computed from the reconstructed horizontal and vertical signal fields according to
\begin{equation}
r_1(T,\lambda)
=
\frac{|\mathcal E_H(T,\lambda)|^2-|\mathcal E_V(T,\lambda)|^2}
{|\mathcal E_H(T,\lambda)|^2+|\mathcal E_V(T,\lambda)|^2},
\label{eq:r1}
\end{equation}
\begin{equation}
r_2(T,\lambda)
=
\frac{2\,\mathrm{Re}\!\left[
\mathcal E_H(T,\lambda)
\mathcal E_V^{*}(T,\lambda)
\right]}
{|\mathcal E_H(T,\lambda)|^2+|\mathcal E_V(T,\lambda)|^2},
\label{eq:r2}
\end{equation}
and
\begin{equation}
r_3(T,\lambda)
=
\frac{2\,\mathrm{Im}\!\left[
\mathcal E_H(T,\lambda)
\mathcal E_V^{*}(T,\lambda)
\right]}
{|\mathcal E_H(T,\lambda)|^2+|\mathcal E_V(T,\lambda)|^2}.
\label{eq:r3}
\end{equation}
Together, these three components completely specify the polarization state at each point in the delay--wavelength space.

The quarter-wave plate located between the sample and the polarizing beam splitter in Fig.~\ref{fig:experiment} is toggled to select the polarization measurement basis. The Stokes vector transforms according to
\begin{equation}
\mathbf r'
=
\mathbf M_{\rm QWP}(\theta_{\rm QWP})\,
\mathbf r,
\label{eq:mueller_transform}
\end{equation}
where $\theta_{\rm QWP}$ is the angle between the slow axis of the quarter-wave plate and the vertical axis of the laboratory frame, and $\mathbf M_{\rm QWP}$ is the corresponding Mueller matrix. For the two quarter-wave plate orientations employed in this work, the transformed Stokes vectors are given by
\begin{equation}
\mathbf r'
=
\mathbf M_{\rm QWP}(0^\circ)\,
\mathbf r
=
(r_1,r_3,-r_2)
\label{eq:stokes_qwp_0}
\end{equation}
and
\begin{equation}
\mathbf r'
=
\mathbf M_{\rm QWP}(45^\circ)\,
\mathbf r
=
(r_3,r_2,-r_1).
\label{eq:stokes_qwp_45}
\end{equation}
These two quarter-wave plate orientations provide direct access to the $r_1$ and $r_3$ components of the Stokes vector through measurements of the normalized intensity difference between the horizontal and vertical polarization channels.

\begin{figure*}[ht]
\centering
\includegraphics[width=0.95\linewidth]{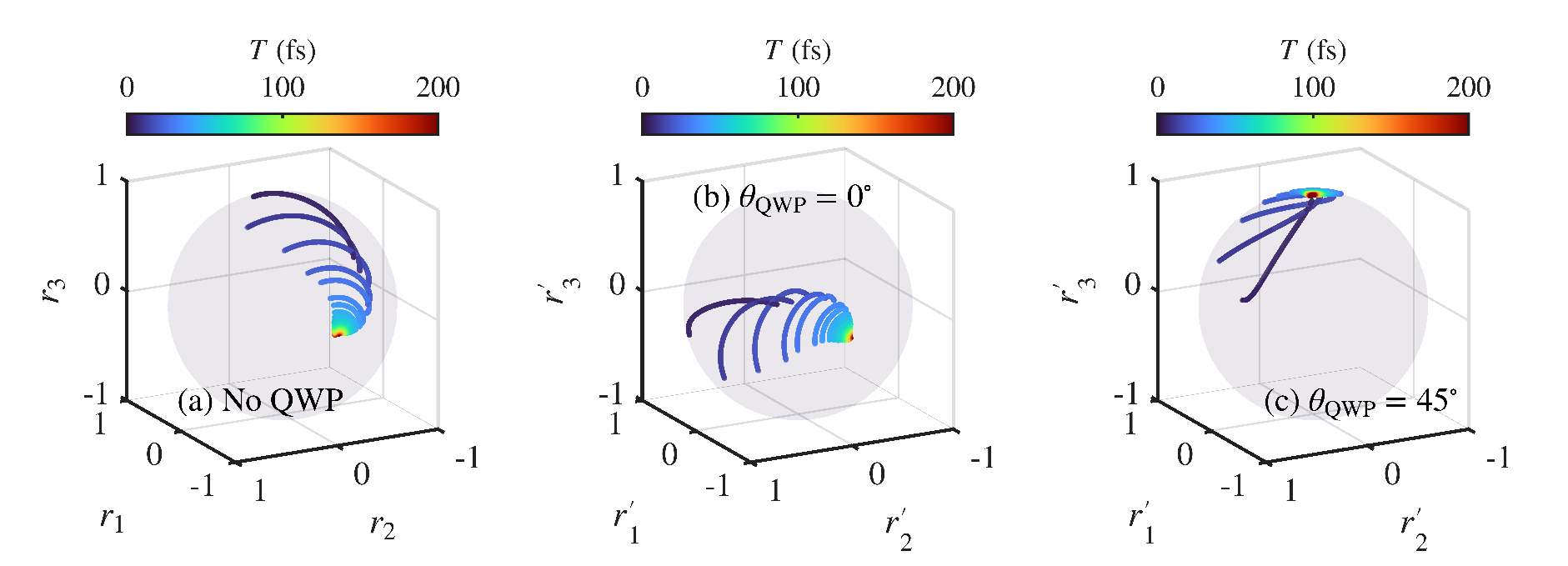}
\caption{Poincar\'e-sphere trajectories computed from the experimentally reconstructed transient grating signal field in the 555--565~nm wavelength range. Panels (a)--(c) show the trajectories for no quarter-wave plate, $\theta_{\mathrm{QWP}}=0^\circ$, and $\theta_{\mathrm{QWP}}=45^\circ$, respectively. The colors correspond to the pump--probe delay time $T$, illustrating the polarization-state evolution driven by spin relaxation. The spread of polarization states at each delay time produces a striped appearance reflecting the wavelength dependence of the signal-field polarization within the selected spectral window.}
\label{fig:poincare}
\end{figure*}

Stokes-vector distributions reconstructed from the transient grating signal field within the 555--565~nm wavelength range are shown in Fig.~\ref{fig:poincare}(a). Spin relaxation produces the largest changes in signal-field ellipticity within this spectral region, providing a broad range of accessible polarization states and motivating its selection for the communication analysis. Without a quarter-wave plate, the polarization-state trajectories evolve toward $r_1=-1$ while the signal-field ellipticity decreases through a reduction in the magnitude of $r_3$. The distribution initially spans a broad range of $r_2$ values owing to the wavelength dependence of the relative amplitude and phase of the field components near the biexciton resonance. As spin relaxation proceeds, the wavelength dependence of the polarization state diminishes and the distribution contracts toward a narrow region of the Poincar\'e sphere localized around $r_1=-1$, yielding a nearly uniform vertically polarized state by $T=200$~fs.

In Figs.~\ref{fig:poincare}(b)--\ref{fig:poincare}(c), the Stokes vectors are transformed according to Eqs.~\eqref{eq:stokes_qwp_0} and \eqref{eq:stokes_qwp_45} to simulate the effect of the quarter-wave plate between the CdSe solution and the SiPM detectors. For $\theta_{\mathrm{QWP}}=0^\circ$, the transformation leaves the $r_1$ component invariant, such that the measured horizontal--vertical intensity difference reflects the progressive reduction in the horizontal field amplitude relative to the vertical field amplitude. For $\theta_{\mathrm{QWP}}=45^\circ$, the quarter-wave plate maps the $r_3$ component onto the $r_1^\prime$ axis, thereby translating relaxation of the signal-field ellipticity into the measured horizontal--vertical intensity difference. At longer delay times, the distributions converge toward distinct regions of the Poincar\'e sphere centered at $r_1^\prime=-1$ and $r_3^\prime=+1$ for the $0^\circ$ and $45^\circ$ quarter-wave plate orientations, respectively. Although neither quarter-wave plate orientation alters the intrinsic spread of the Stokes-vector distribution on the Poincar\'e sphere, the projected width along the $r_1^\prime$ measurement axis remains unchanged for the $0^\circ$ orientation but generally differs for the $45^\circ$ orientation.

The polarization states are decoded by separating the horizontal and vertical signal-field components with a polarizing beam splitter positioned after the quarter-wave plate in Fig.~\ref{fig:experiment}. The resulting normalized intensity difference corresponds to the $r_1^\prime$ component of the transformed Stokes vector. Following our previous work \cite{ganPoincareSphere2026}, each spectral component within the wavelength range selected by the bandpass filter is assigned equal weight. At delay time $T$, the mean polarization contrast is obtained by averaging the $r_1^\prime$ components,
\begin{equation}
\overline{P}(T)
=
\frac{1}{N_\lambda}
\sum_{k=1}^{N_\lambda}
r^\prime_{1,k}(T),
\label{eq:Pmean}
\end{equation}
where the sum is taken over the reconstructed wavelengths $\lambda_k$ within the 555--565~nm spectral window, and $N_\lambda$ is the total number of wavelength points. The corresponding mean-square polarization contrast is
\begin{equation}
\left\langle P^2(T)\right\rangle
=
\frac{1}{N_\lambda}
\sum_{k=1}^{N_\lambda}
\left[r_{1,k}^\prime(T)\right]^2.
\label{eq:Pmeansq}
\end{equation}
The spread of the projected polarization states along the $r_1^\prime$ measurement axis is quantified by the variance,
\begin{equation}
\begin{aligned}
\sigma_P^2(T)
&=
\frac{1}{N_\lambda}
\sum_{k=1}^{N_\lambda}
\left[
r_{1,k}^\prime(T)-\overline{P}(T)
\right]^2\\
&=
\left\langle P^2(T)\right\rangle
-
\overline{P}^{\,2}(T).
\end{aligned}
\label{eq:Pvar}
\end{equation}
Together, these quantities characterize the delay-dependent evolution of the projected polarization-state distributions.

\begin{figure*}[ht]
    \centering
    \includegraphics[width=0.9\linewidth]{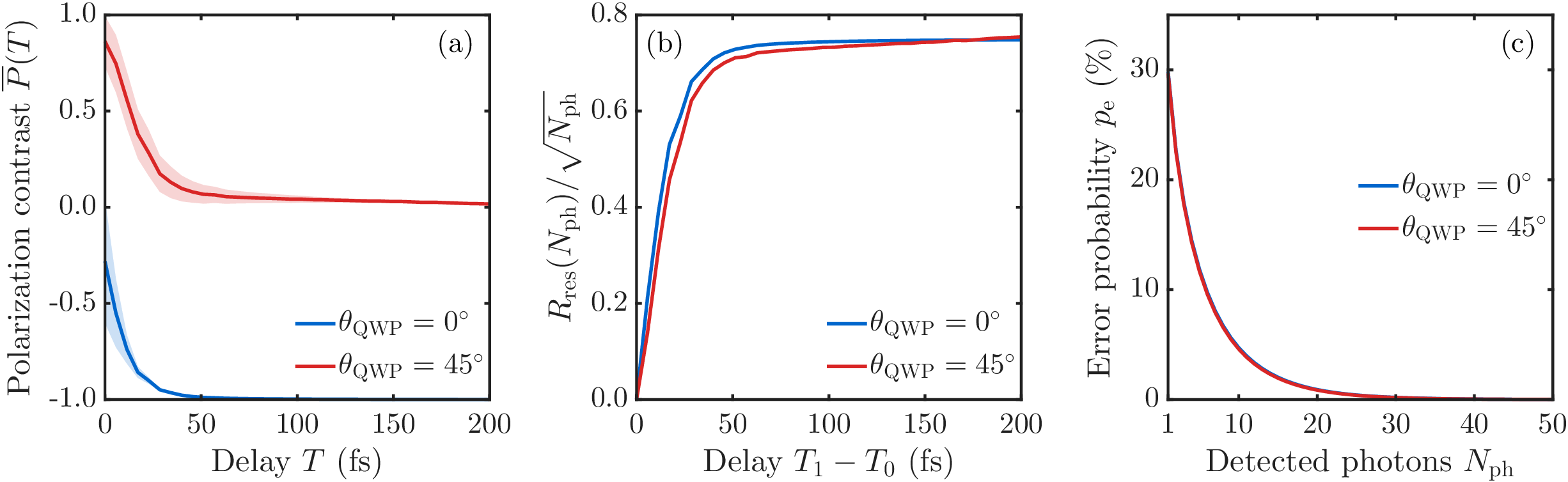}
\caption{Communication performance metrics derived from the experimentally reconstructed signal field over the 555--565~nm spectral window. (a) Mean polarization contrast $\overline{P}(T)$ obtained from the $r_1^\prime$ component of the transformed Stokes vector, with shaded regions indicating the spectral standard deviations $\pm\sigma_P(T)$. (b) Dependence of the normalized resolution parameter $R_{\rm res}(N_{\rm ph})/\sqrt{N_{\rm ph}}$ on the delay separation $T_1-T_0$ for a fixed reference delay of $T_0=0$~fs. (c) Predicted bit-error probability $p_{\rm e}$ as a function of the number of detected photons for the encoded delay pair $T_0=0$~fs and $T_1=200$~fs.}
\label{fig:resolution}
\end{figure*}

The reconstructed signal field is used to evaluate the mean polarization contrast as a function of population time $T$ in Fig.~\ref{fig:resolution}(a). For $\theta_{\mathrm{QWP}}=0^\circ$, spin relaxation causes $\overline{P}(T)$ to decrease from approximately $-0.28$ to $-1.00$ within 100~fs, reflecting the evolution toward vertical polarization. For $\theta_{\mathrm{QWP}}=45^\circ$, the same spin-driven dynamics reduce $\overline{P}(T)$ from $0.86$ to $0.00$ by suppressing the signal-field ellipticity. Because these projections onto the $r_1^\prime$ axis represent different characteristics of the signal field, the magnitude of the delay-dependent change in $\overline{P}(T)$ can depend strongly on the quarter-wave plate orientation, as demonstrated previously for 2D-OIHP systems \cite{fengNonlinearOpticalQuantum2026,ganPoincareSphere2026}; however, neither quarter-wave plate orientation offers a substantial advantage in the range of polarization contrasts accessible through spin relaxation in the CdSe solution. The widths of the projected polarization-state distributions, indicated by the shaded regions in Fig.~\ref{fig:resolution}(a), reflect the wavelength dependence of the signal-field polarization and diminish as the signal field approaches a nearly uniform vertically polarized state.

The distinguishability of the two encoded polarization states is determined by the separation of their mean polarization contrasts relative to the statistical uncertainties of the corresponding photon-counting measurements. The wavelength-averaged binomial variance per detected photon is $1-\langle P^2(T)\rangle$, while the wavelength dependence of the polarization contrast contributes a variance of $\sigma_P^2(T)$. According to Eq.~\eqref{eq:Pvar}, these two contributions sum to $1-\overline{P}^{\,2}(T)$, which represents the total variance per detected photon in the wavelength-integrated measurement. The resolution for two encoded delay times, $T_0$ and $T_1$, is then given by \cite{ganPoincareSphere2026}
\begin{equation}
R_{\rm res}(N_{\rm ph})
=
\frac{
\sqrt{N_{\rm ph}}\,
\left|
\overline{P}(T_1)
-
\overline{P}(T_0)
\right|
}{
\sqrt{
2
-
\overline{P}^{\,2}(T_0)
-
\overline{P}^{\,2}(T_1)
}
},
\label{eq:Rres}
\end{equation}
where $N_{\rm ph}$ is the number of detected photons accumulated for each encoded state. Assuming Gaussian statistics, the bit-error probability is expressed as
\begin{equation}
p_{\rm e}
=
\frac{1}{2}
\operatorname{erfc}
\!\left(
\frac{R_{\rm res}(N_{\rm ph})}{2}
\right),
\label{eq:Pe}
\end{equation}
enabling the expected communication performance to be evaluated directly from the reconstructed signal field.

The polarization-state resolution is computed from the reconstructed transient grating signal fields by varying the encoding delay $T_1$ while holding $T_0=0$~fs fixed, as shown in Fig.~\ref{fig:resolution}(b). Dividing $R_{\rm res}(N_{\rm ph})$ by $\sqrt{N_{\rm ph}}$ yields a photon-number-independent measure of the distinguishability of the encoded polarization states. The normalized resolutions computed for $\theta_{\rm QWP}=0^\circ$ and $45^\circ$ closely agree over the full delay range, increasing monotonically to maximum values of $\sim$0.75 at $T_1=200$~fs. Because reliable bit discrimination is typically achieved near $R_{\rm res}(N_{\rm ph})=3$ \cite{fengNonlinearOpticalQuantum2026,ganPoincareSphere2026}, these resolutions indicate that $\sim$16 detected photons per bit are sufficient for reliable decoding. In Fig.~\ref{fig:resolution}(c), the corresponding bit-error probabilities calculated at $N_{\rm ph}=16$ are $\sim$1.7\% for both $\theta_{\rm QWP}=0^\circ$ and $45^\circ$. Although the bit-error probability is nearly independent of the quarter-wave plate orientation for the colloidal CdSe quantum dots, this behavior does not necessarily generalize to spin-driven semiconductor systems. For example, the corresponding values of $p_{\rm e}$ differ by a factor of $\sim$20 for $\theta_{\rm QWP}=0^\circ$ and $45^\circ$ in 2D-OIHP quantum wells \cite{ganPoincareSphere2026}.

\begin{figure*}[ht]
\centering
\includegraphics[width=0.95\linewidth]{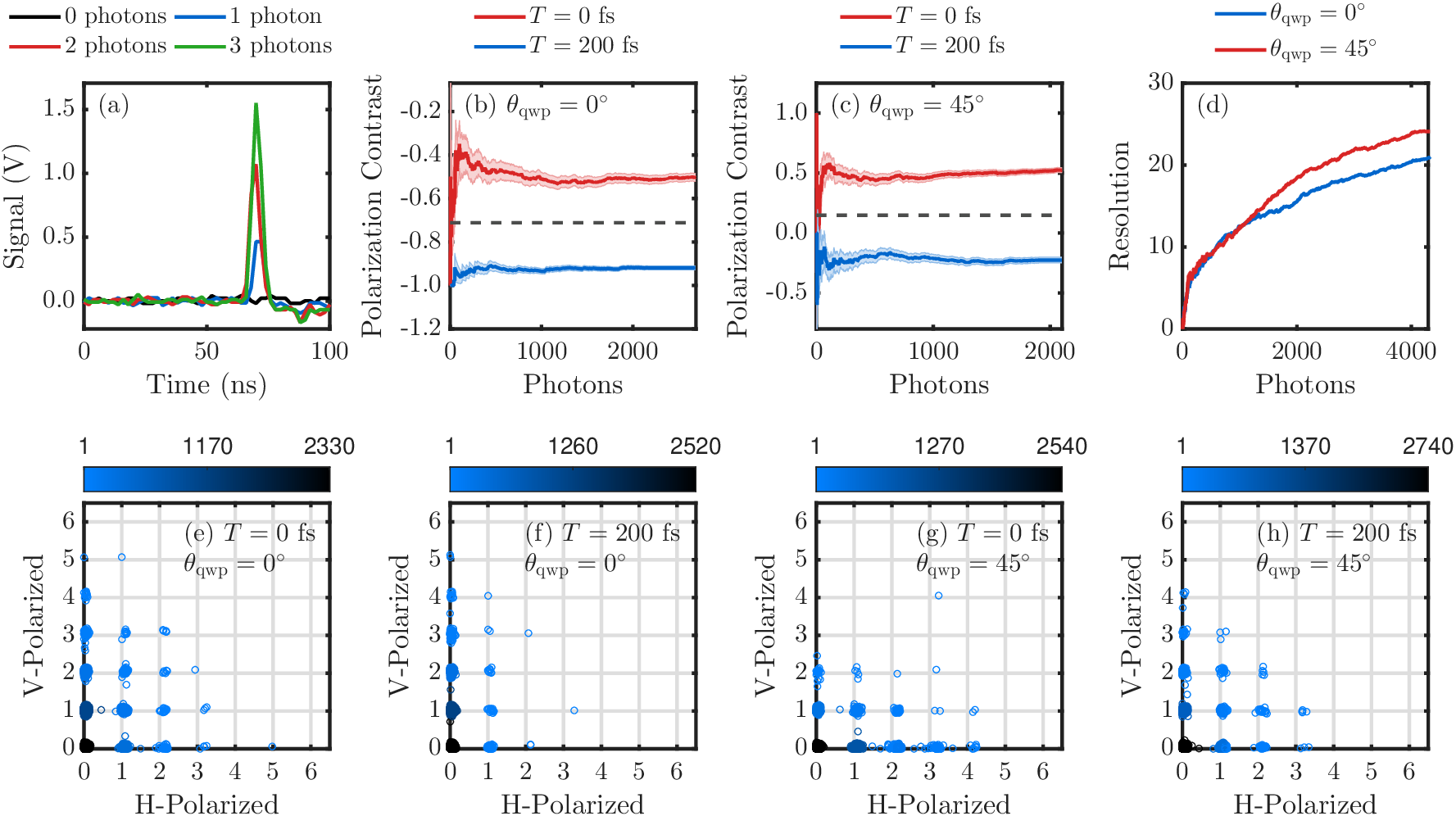}
\caption{Photon-resolved transient grating signals measured within the 555--565~nm spectral window. (a) Silicon photomultiplier output exhibiting discrete voltage levels corresponding to integer multiples of the single-photoelectron response. (b)--(c) Convergence of the mean polarization contrasts $\bar{P}^{(M)}$ and standard errors $\sigma_{P}^{(M)}$ measured at the indicated pump--probe delay times and quarter-wave plate angles $\theta_{\mathrm{QWP}}$. (d) Experimental resolution $R_\mathrm{res}^{(M)}$ for quarter-wave plate angles of $\theta_{\mathrm{QWP}}=0^\circ$ and $45^\circ$. (e)--(h) Joint distributions of horizontally and vertically polarized photon counts measured at the indicated pump--probe delay times and quarter-wave plate angles. }
\label{fig:photon_detection}
\end{figure*}

\subsection{Nonlinear Optical Quantum Communication} 
\label{sec:qu_comm}

The communication performance metrics predicted from the reconstructed signal field are tested experimentally using photon-resolved transient grating measurements. The detector output displayed in Fig.~\ref{fig:photon_detection}(a) consists of discrete voltage peaks corresponding to integer multiples of the single-photoelectron response, enabling resolution of the detected photon number on a shot-by-shot basis \cite{fengNonlinearOpticalQuantum2026,ganPoincareSphere2026}. Within the 555--565~nm range of the bandpass filter, the experimentally measured mean polarization contrasts shown in Figs.~\ref{fig:photon_detection}(b) and \ref{fig:photon_detection}(c) are computed from the photon counts recorded over $M$ laser pulses according to
\begin{equation}
\begin{aligned}
\bar{P}&^{(M)}\!\left(T,\theta_{\rm QWP}\right)
\\[4pt]
&\quad=
\frac{1}{M_{\rm valid}}
\sum_{k\in\mathcal{V}}
\frac{
n_{k,H}\!\left(T,\theta_{\rm QWP}\right)
-
n_{k,V}\!\left(T,\theta_{\rm QWP}\right)
}{
n_{k,H}\!\left(T,\theta_{\rm QWP}\right)
+
n_{k,V}\!\left(T,\theta_{\rm QWP}\right)
},
\end{aligned}
\end{equation}
where $n_{k,H}$ and $n_{k,V}$ denote the numbers of horizontally and vertically polarized photons detected during the $k$th laser pulse, $\mathcal{V}$ denotes the set of pulses with nonzero total photon counts, and $M_{\rm valid}$ is the number of such pulses. The shaded regions represent the standard error,
\begin{equation}
\begin{aligned}
\sigma_{P}^{(M)}\!&\left(T,\theta_{\rm QWP}\right)
=
\frac{1}{\sqrt{M_{\rm valid}\left(M_{\rm valid}-1\right)}}
\\[4pt]
&\quad\times
\sqrt{
\sum_{k\in\mathcal{V}}
\!\left[
P_k\!\left(T,\theta_{\rm QWP}\right)
-
\bar{P}^{(M)}\!\left(T,\theta_{\rm QWP}\right)
\right]^2
},
\end{aligned}
\label{eq:sigmaP}
\end{equation}
with $P_k$ denoting the polarization contrast for the $k$th laser pulse. The experimental resolution is evaluated separately for each quarter-wave plate angle,
\begin{equation}
\begin{aligned}
R_\mathrm{res}&^{(M)}\!\left(\theta_{\mathrm{QWP}}\right)
\\[4pt]
&\quad=
\frac{\big|
\bar{P}^{(M)}\!\left(T_0, \theta_{\mathrm{QWP}}\right)
-
\bar{P}^{(M)}\!\left(T_1, \theta_{\mathrm{QWP}}\right)
\big|}
{\sqrt{
\left[\sigma_{P}^{(M)}\!\left(T_0, \theta_{\mathrm{QWP}}\right)\right]^{2}
+
\left[\sigma_{P}^{(M)}\!\left(T_1, \theta_{\mathrm{QWP}}\right)\right]^{2}}},
\end{aligned}
\label{eq:R}
\end{equation}
where the encoded delays are $T_0=0$~fs and $T_1=200$~fs. Unlike Eq.~\eqref{eq:Rres}, the experimentally determined resolution is computed directly from the measured photon-count distributions, with the effects of binomial detection statistics naturally incorporated into the standard errors rather than being introduced as separate terms. The joint distributions of horizontally and vertically polarized photon counts used to evaluate the experimental communication metrics are shown in Figs.~\ref{fig:photon_detection}(e)--\ref{fig:photon_detection}(h).

For both quarter-wave plate orientations, the polarization contrasts presented in Figs.~\ref{fig:photon_detection}(b) and \ref{fig:photon_detection}(c) converge toward stable values after the accumulation of hundreds of photons. Because the signal intensity is directly measured, the photon-resolved measurements are more susceptible to scattered light than transient grating experiments employing interferometric detection. We find that this background tends to reduce the measured polarization contrasts by 0.1--0.3 at $\theta_{\mathrm{QWP}}=45^\circ$, depending on the effectiveness of spatial filtering after the sample. Nevertheless, the measured contrast difference of $\sim$0.7 between $T=0$ and $200$~fs agrees well with the reconstructed-field predictions in Fig.~\ref{fig:resolution}(a). The resolutions plotted in Fig.~\ref{fig:photon_detection}(d) increase steadily as the statistical uncertainties in the polarization contrasts diminish, reaching values greater than 20 after the accumulation of several thousand photons. Importantly, the polarization states can be distinguished using substantially fewer photons, consistent with our previous demonstration of reliable message transmission at resolution values near 3 \cite{fengNonlinearOpticalQuantum2026,ganPoincareSphere2026}.

\begin{figure*}[ht]
\centering
\includegraphics[width=0.85\linewidth]{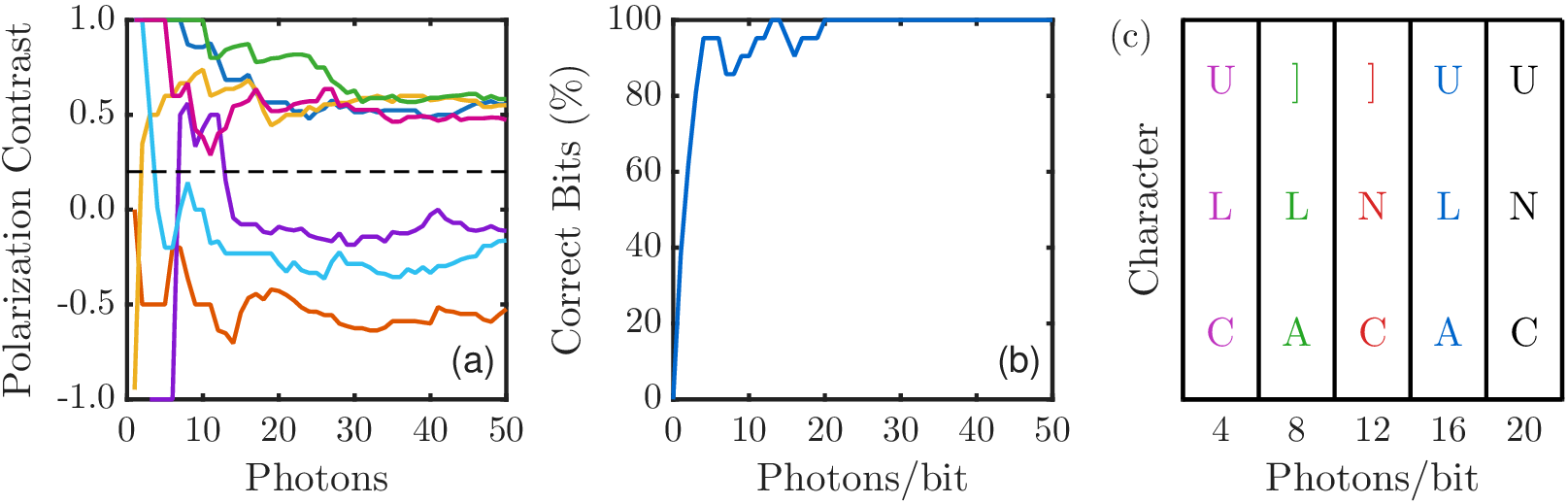}
\caption{The three ASCII characters spelling ``UNC'' are transmitted using four-wave-mixing signal photons generated by a CdSe quantum dot solution and detected within the 555--565~nm spectral window at a quarter-wave plate orientation of $\theta_{\rm QWP}=45^\circ$. (a) Polarization-contrast trajectories corresponding to the seven bits encoding the ASCII character ``U.'' (b) Percentage of correctly decoded bits across the full 21-bit ASCII message as a function of the accumulated photon number per bit. (c) Snapshots of the decoded ASCII message at selected accumulated photon numbers per bit. }
\label{fig:communication}
\end{figure*}

To demonstrate information transmission, the three characters spelling ``UNC'' are encoded as a 21-bit ASCII message in Fig.~\ref{fig:communication}. Binary values are assigned using the polarization contrasts measured at the randomly interleaved delay times $T=0$ and $200$~fs, while the quarter-wave plate orientation is independently toggled between $\theta_{\mathrm{QWP}}=0^\circ$ and $45^\circ$. The recorded photon counts are subsequently sorted according to the delay-time and quarter-wave plate settings, and only matching basis choices are retained for decoding, analogous to the basis-reconciliation procedures employed in foundational quantum communication protocols \cite{gisinQuantumCryptography2002,bennettQuantumCryptographyPublic2014,xuSecureQuantumKey2020}. Figure~\ref{fig:communication}(a) displays the polarization-contrast trajectories corresponding to the seven-bit ASCII code for the capital letter ``U.'' Bit values are assigned according to whether the measured polarization contrast falls below or above a threshold value of $\sim$0.2, represented by the horizontal dashed line. Although the trajectories fluctuate substantially at low photon numbers, they separate to opposite sides of the decision threshold as photons are accumulated, enabling reliable bit discrimination.

Figure~\ref{fig:communication}(b) shows that the percentage of correctly decoded bits increases with the number of accumulated photons. Near-unity decoding accuracy is achieved with $\sim$20 photons per bit, in agreement with the bit-error probability predicted from the reconstructed signal field in Fig.~\ref{fig:resolution}. The corresponding message snapshots displayed in Fig.~\ref{fig:communication}(c) provide a direct visualization of the decoding process. At low photon numbers, statistical fluctuations lead to incorrectly assigned characters, whereas the transmitted message progressively converges toward the three-character sequence ``UNC'' as additional photons are accumulated. These results demonstrate that the polarization-encoding performance of the CdSe quantum dots can be predicted from the reconstructed nonlinear optical signal field.

\section{Conclusion}

In summary, the present work demonstrates that isotropic ensembles of colloidal CdSe quantum dots can serve as spin-driven nonlinear optical light sources for polarization-encoded quantum communication. Transient absorption spectroscopy establishes a spin-relaxation time of $\sim$70~fs for the CdSe quantum dots. Interferometric reconstruction of the transient grating signal fields permits representation of the polarization states on a Poincar\'e sphere and prediction of communication performance metrics from the resulting Stokes-vector trajectories. Consistent with earlier studies of 2D-OIHP materials \cite{fengNonlinearOpticalQuantum2026,ganPoincareSphere2026}, the greatest distinguishability occurs on the low-energy side of a biexciton resonance associated with nominally antiparallel exciton spins, where spin relaxation induces large variations in the signal-field ellipticity. Photon-resolved measurements confirm these field-based predictions and demonstrate that the polarization states can be reliably distinguished after accumulating $\sim$20 detected photons per bit, enabling successful transmission of the 21-bit ASCII message ``UNC.'' The ability to predict and experimentally quantify the number of detected photons required per decoded bit provides a common basis for comparing the intrinsic polarization-encoding capacities of different semiconductor materials and electronic resonances.

While the polarization states employed in quantum communication are typically prepared through external optical modulation, four-wave-mixing signal photons radiated by nanoscale semiconductor systems possess material-intrinsic polarizations that are tunable through the incident laser pulse sequence. The present findings identify exciton fine structure and spin-dependent population dynamics as material properties that can be exploited to produce controllable signal-field ellipticities. Since four-wave mixing provides access to both single-exciton and biexciton resonances, it can generate diverse polarization states by tuning the excitation-pulse delays, polarizations, and wavelengths. Although photoluminescence-based light sources can support single-photon generation, conventional excitonic emission occurs from singly excited states, with exciton thermalization limiting the ability to target specific resonances. Future opportunities include extending these concepts to nonlinear optical processes that generate nonclassical light, where material-intrinsic state preparation may ultimately be combined with entangled-photon generation for quantum information processing. More generally, these findings motivate closer integration of nonlinear optical spectroscopy and quantum information science.

\section*{Supplementary Material}

We present CdSe quantum dot size distributions, the procedure for deconvolving the spin-relaxation dynamics, transient absorption fitting parameters, and additional experimental data sets.

\begin{acknowledgments}
This work is supported by the National Science Foundation under Grant CHE-2547606. This work was performed in part at the Chapel Hill Analytical and Nanofabrication Laboratory, CHANL, a member of the North Carolina Research Triangle Nanotechnology Network, RTNN, which is supported by the National Science Foundation, Grant ECCS-1542015, as part of the National Nanotechnology Coordinated Infrastructure, NNCI.
\end{acknowledgments}

\section*{Conflicts of Interest }
The authors have no conflicts to disclose.

\section*{Data Availability}
The data that support the findings of this study are available from the corresponding author upon reasonable request. 

%\section*{References}

\bibliography{ZoteroLibraryAbbrev2}

@article{andrewsThreedimensionalRotationalAverages1977,
  title = {On Three-dimensional Rotational Averages},
  author = {Andrews, D. L. and Thirunamachandran, T.},
  year = 1977,
  journal = {J. Chem. Phys.},
  volume = {67},
  number = {11},
  pages = {5026--5033},
  issn = {0021-9606},
  doi = {10.1063/1.434725}
}

@article{bennettQuantumCryptographyPublic2014,
  title = {Quantum Cryptography: {{Public}} Key Distribution and Coin Tossing},
  author = {Bennett, Charles H. and Brassard, Gilles},
  year = {2014},
  journal = {Theor. Comput. Sci.},
  volume = {560},
  pages = {7--11},
  issn = {0304-3975},
  doi = {10.1016/j.tcs.2014.05.025}
}

@article{bourelleHowExcitonInteractions2020,
  title = {How {{Exciton Interactions Control Spin-Depolarization}} in {{Layered Hybrid Perovskites}}},
  author = {Bourelle, Sean A. and Shivanna, Ravichandran and Camargo, Franco V. A. and Ghosh, Soumen and Gillett, Alexander J. and Senanayak, Satyaprasad P. and Feldmann, Sascha and Eyre, Lissa and Ashoka, Arjun and {van de Goor}, Tim W. J. and Abolins, Haralds and Winkler, Thomas and Cerullo, Giulio and Friend, Richard H. and Deschler, Felix},
  year = 2020,
  month = aug,
  journal = {Nano Lett.},
  volume = {20},
  number = {8},
  pages = {5678--5685},
  issn = {1530-6984},
  doi = {10.1021/acs.nanolett.0c00867}
}

@article{bourelleOpticalControlExciton2022,
  title = {Optical Control of Exciton Spin Dynamics in Layered Metal Halide Perovskites via Polaronic State Formation},
  author = {Bourelle, Sean A. and Camargo, Franco V. A. and Ghosh, Soumen and Neumann, Timo and {van de Goor}, Tim W. J. and Shivanna, Ravichandran and Winkler, Thomas and Cerullo, Giulio and Deschler, Felix},
  year = 2022,
  month = jun,
  journal = {Nat. Commun.},
  volume = {13},
  number = {1},
  pages = {3320},
  issn = {2041-1723},
  doi = {10.1038/s41467-022-30953-w}
}

@article{curtyInterceptresendAttacksBennettBrassard2005,
  title = {Intercept-Resend Attacks in the {{Bennett-Brassard}} 1984 Quantum-Key-Distribution Protocol with Weak Coherent Pulses},
  author = {Curty, Marcos and L{\"u}tkenhaus, Norbert},
  year = 2005,
  month = jun,
  journal = {Phys. Rev. A},
  volume = {71},
  number = {6},
  pages = {062301},
  publisher = {American Physical Society},
  doi = {10.1103/PhysRevA.71.062301},
  urldate = {2026-09-24}
}

@article{efrosBandedgeExcitonQuantum1996,
  title = {Band-Edge Exciton in Quantum Dots of Semiconductors with a Degenerate Valence Band: {{Dark}} and Bright Exciton States},
  shorttitle = {Band-Edge Exciton in Quantum Dots of Semiconductors with a Degenerate Valence Band},
  author = {Efros, {\relax Al}. L. and Rosen, M. and Kuno, M. and Nirmal, M. and Norris, D. J. and Bawendi, M.},
  year = 1996,
  month = aug,
  journal = {Phys. Rev. B},
  volume = {54},
  number = {7},
  pages = {4843--4856},
  publisher = {American Physical Society},
  doi = {10.1103/PhysRevB.54.4843},
  urldate = {2026-06-08}
}

@article{efrosLuminescencePolarizationCdSe1992,
  title = {Luminescence Polarization of {{CdSe}} Microcrystals},
  author = {Efros, {\relax Al}. L.},
  year = 1992,
  month = sep,
  journal = {Phys. Rev. B},
  volume = {46},
  number = {12},
  pages = {7448--7458},
  publisher = {American Physical Society},
  doi = {10.1103/PhysRevB.46.7448},
  urldate = {2026-06-08}
}

@article{fengNonlinearOpticalSignatures2025,
  title = {Nonlinear Optical Signatures of Spin Relaxation in {{2D}} Perovskites},
  author = {Feng, Shuyue and Badalis, Christopher J. and Gloor, Camryn J. and Zhong, Xiaowei and Gan, Zijian and You, Wei and Moran, Andrew M.},
  year = 2025,
  journal = {J. Chem. Phys.},
  volume = {162},
  number = {13},
  pages = {134202},
  issn = {0021-9606},
  doi = {10.1063/5.0255426}
}

@article{fengNonlinearOpticalQuantum2026,
  title = {Nonlinear Optical Quantum Communication with a Two-Dimensional Perovskite Light Source},
  author = {Feng, Shuyue and Gan, Zijian and Gloor, Camryn J. and You, Wei and Moran, Andrew M.},
  year = 2026,
  month = feb,
  journal = {J. Chem. Phys.},
  volume = {164},
  number = {7},
  pages = {074203},
  issn = {0021-9606},
  doi = {10.1063/5.0314600},
  urldate = {2026-04-29}
}

@article{florWavelengthDependentSpinExcitation2023,
  title = {Wavelength-{{Dependent Spin Excitation}} with {{Circularly Polarized Light}} in {{CdSe Nanoplatelets}}},
  author = {Flor, Baxter and Zeman, Charles J. IV and Ma, Xuedan and Schatz, George C.},
  year = 2023,
  month = jul,
  journal = {J. Phys. Chem. C},
  volume = {127},
  number = {29},
  pages = {14317--14325},
  publisher = {American Chemical Society},
  issn = {1932-7447},
  doi = {10.1021/acs.jpcc.3c02767},
  urldate = {2026-06-19}
}

@article{gallagherHeterodyneDetectionComplete1998,
  title = {Heterodyne Detection of the Complete Electric Field of Femtosecond Four-Wave Mixing Signals},
  author = {Gallagher, Sarah M. and Albrecht, Allison W. and Hybl, John D. and Landin, Brett L. and Rajaram, Bhavani and Jonas, David M.},
  year = 1998,
  month = aug,
  journal = {J. Opt. Soc. Am. B},
  volume = {15},
  number = {8},
  pages = {2338--2345},
  doi = {10.1364/JOSAB.15.002338}
}

@article{ganMotionalNarrowingSpin2025,
  title = {Motional Narrowing of Spin Relaxation in {{2D}} Perovskites by Correlated Exciton Fluctuations},
  author = {Gan, Zijian and Feng, Shuyue and Gloor, Camryn J. and Zhong, Xiaowei and You, Wei and Moran, Andrew M.},
  year = 2025,
  month = oct,
  journal = {J. Chem. Phys.},
  volume = {163},
  number = {16},
  pages = {164203},
  issn = {0021-9606},
  doi = {10.1063/5.0293857},
  urldate = {2025-11-16}
}

@article{ganPoincareSphere2026,
  title = {Poincar\'e Sphere Representation of Spin-Driven Polarization Encoding in Two-Dimensional Perovskite Light Sources},
  author = {Gan, Zijian and Feng, Shuyue and Gloor, Camryn J. and You, Wei and Moran, Andrew M.},
  year = 2026,
  month = nov,
  journal = {J. Chem. Phys.},
  volume = {165},
  number = {19},
  pages = {191102},
  issn = {0021-9606},
  doi = {10.1063/5.0355147},
  urldate = {2026-11-25}
}

@article{geiregatThermodynamicEquilibriumExcitons2019,
  title = {Thermodynamic {{Equilibrium}} between {{Excitons}} and {{Excitonic Molecules Dictates Optical Gain}} in {{Colloidal CdSe Quantum Wells}}},
  author = {Geiregat, Pieter and Tomar, Renu and Chen, Kai and Singh, Shalini and Hodgkiss, Justin M. and Hens, Zeger},
  year = 2019,
  month = jul,
  journal = {J. Phys. Chem. Lett.},
  volume = {10},
  number = {13},
  pages = {3637--3644},
  doi = {10.1021/acs.jpclett.9b01607}
}

@article{gisinQuantumCryptography2002,
  title = {Quantum Cryptography},
  author = {Gisin, Nicolas and Ribordy, Gr{\'e}goire and Tittel, Wolfgang and Zbinden, Hugo},
  year = 2002,
  month = mar,
  journal = {Rev. Mod. Phys.},
  volume = {74},
  number = {1},
  pages = {145--195},
  publisher = {American Physical Society},
  doi = {10.1103/RevModPhys.74.145},
  urldate = {2025-12-26}
}

@article{glazovSpinValleyDynamics2015,
  title = {Spin and Valley Dynamics of Excitons in Transition Metal Dichalcogenide Monolayers},
  author = {Glazov, M. M. and Ivchenko, E. L. and Wang, G. and Amand, T. and Marie, X. and Urbaszek, B. and Liu, B. L.},
  year = 2015,
  journal = {Phys. Status Solidi B},
  volume = {252},
  number = {11},
  pages = {2349--2362},
  issn = {1521-3951},
  doi = {10.1002/pssb.201552211},
  urldate = {2026-11-28},
  copyright = {\copyright{} 2015 WILEY-VCH Verlag GmbH \& Co. KGaA, Weinheim},
  langid = {english}
}

@article{goodnoDiffractiveOpticsBasedHeterodyneDetected1999,
  title = {Diffractive {{Optics-Based Heterodyne-Detected Grating Spectroscopy}}: {{Application}} to {{Ultrafast Protein Dynamics}}},
  author = {Goodno, Gregory D. and Astinov, Vladimir and Miller, R. J. Dwayne},
  year = 1999,
  month = jan,
  journal = {J. Phys. Chem. B},
  volume = {103},
  number = {4},
  pages = {603--607},
  issn = {1520-6106},
  doi = {10.1021/jp983649n}
}

@article{goodnoUltrafastHeterodynedetectedTransientgrating1998,
  title = {Ultrafast Heterodyne-Detected Transient-Grating Spectroscopy Using Diffractive Optics},
  author = {Goodno, Gregory D. and Dadusc, Gami and Miller, R. J. Dwayne},
  year = 1998,
  month = jun,
  journal = {JOSA B},
  volume = {15},
  number = {6},
  pages = {1791--1794},
  publisher = {Optica Publishing Group},
  issn = {1520-8540},
  doi = {10.1364/JOSAB.15.001791},
  urldate = {2026-11-29},
  copyright = {\copyright{} 1998 Optical Society of America},
  langid = {english}
}

@article{haqueSpinEffectsMetal2025,
  title = {Spin Effects in Metal Halide Perovskite Semiconductors},
  author = {Haque, Md Azimul and Beard, Matthew C.},
  year = 2025,
  month = apr,
  journal = {Nanoscale},
  volume = {17},
  number = {16},
  pages = {9895--9906},
  issn = {2040-3364},
  doi = {10.1039/d5nr00127g},
  urldate = {2026-11-28}
}

@article{huxterSpinRelaxationZinc2010,
  title = {Spin Relaxation in Zinc Blende and Wurtzite {{CdSe}} Quantum Dots},
  author = {Huxter, Vanessa M. and Kim, Jeongho and Lo, Shun S. and Lee, Anna and Nair, P. Sreekumari and Scholes, Gregory D.},
  year = {2010},
  journal = {Chem. Phys. Lett.},
  volume = {491},
  number = {4},
  pages = {187--192},
  issn = {0009-2614},
  doi = {10.1016/j.cplett.2010.03.081}
}

@article{hyblTwodimensionalFourierTransform2001,
  title = {Two-Dimensional {{Fourier}} Transform Electronic Spectroscopy},
  author = {Hybl, John D. and Albrecht Ferro, Allison and Jonas, David M.},
  year = 2001,
  month = oct,
  journal = {J. Chem. Phys.},
  volume = {115},
  number = {14},
  pages = {6606--6622},
  issn = {0021-9606},
  doi = {10.1063/1.1398579}
}

@article{jeffriesSurfaceLigandVibrations2026,
  title = {Surface {{Ligand Vibrations Resolve Exciton Fine Structure}} in {{Quantum Dots}}},
  author = {Jeffries, William R. and Beck, Ryan A. and Sandeno, Soren F. and Zion, Tallie and Li, Xiaosong and Cossairt, Brandi M. and Khalil, Munira},
  year = 2026,
  month = aug,
  journal = {J. Phys. Chem. Lett.},
  volume = {17},
  number = {33},
  pages = {9587--9594},
  issn = {1948-7185},
  doi = {10.1021/acs.jpclett.6c02125},
  urldate = {2026-11-28}
}

@article{kimExcitonFineStructure2009,
  title = {Exciton {{Fine Structure}} and {{Spin Relaxation}} in {{Semiconductor Colloidal Quantum Dots}}},
  author = {Kim, Jeongho and Wong, Cathy Y. and Scholes, Gregory D.},
  year = 2009,
  month = aug,
  journal = {Acc. Chem. Res.},
  volume = {42},
  number = {8},
  pages = {1037--1046},
  issn = {0001-4842},
  doi = {10.1021/ar8002046}
}

@article{loDecoyStateQuantum2005,
  title = {Decoy {{State Quantum Key Distribution}}},
  author = {Lo, Hoi-Kwong and Ma, Xiongfeng and Chen, Kai},
  year = {2005},
  journal = {Phys. Rev. Lett.},
  volume = {94},
  number = {23},
  pages = {230504},
  doi = {10.1103/PhysRevLett.94.230504}
}

@article{maExcitonSpinRelaxation2012,
  title = {Exciton {{Spin Relaxation}} in {{Colloidal CdSe Quantum Dots}} at {{Room Temperature}}},
  author = {Ma, Hong and Jin, Zuanming and Zhang, Zhengbing and Li, Gaofang and Ma, Guohong},
  year = 2012,
  month = feb,
  journal = {J. Phys. Chem. A},
  volume = {116},
  number = {9},
  pages = {2018--2023},
  issn = {1089-5639},
  doi = {10.1021/jp2116643},
  urldate = {2026-08-07}
}

@article{maiManyBodyEffectsValleytronics2014,
  title = {Many-{{Body Effects}} in {{Valleytronics}}: {{Direct Measurement}} of {{Valley Lifetimes}} in {{Single-Layer MoS2}}},
  shorttitle = {Many-{{Body Effects}} in {{Valleytronics}}},
  author = {Mai, Cong and Barrette, Andrew and Yu, Yifei and Semenov, Yuriy G. and Kim, Ki Wook and Cao, Linyou and Gundogdu, Kenan},
  year = 2014,
  month = jan,
  journal = {Nano Lett.},
  volume = {14},
  number = {1},
  pages = {202--206},
  publisher = {American Chemical Society},
  issn = {1530-6984},
  doi = {10.1021/nl403742j},
  urldate = {2025-11-26}
}

@article{maznevOpticalHeterodyneDetection1998,
  title = {Optical Heterodyne Detection of Laser-Induced Gratings},
  author = {Maznev, A. A. and Nelson, K. A. and Rogers, J. A.},
  year = 1998,
  month = aug,
  journal = {Opt. Lett.},
  volume = {23},
  number = {16},
  pages = {1319--1321},
  doi = {10.1364/OL.23.001319}
}

@article{scaraniSecurityPracticalQuantum2009,
  title = {The Security of Practical Quantum Key Distribution},
  author = {Scarani, Valerio and {Bechmann-Pasquinucci}, Helle and Cerf, Nicolas J. and Du{\v s}ek, Miloslav and L{\"u}tkenhaus, Norbert and Peev, Momtchil},
  year = 2009,
  month = sep,
  journal = {Rev. Mod. Phys.},
  volume = {81},
  number = {3},
  pages = {1301--1350},
  publisher = {American Physical Society},
  doi = {10.1103/RevModPhys.81.1301},
  urldate = {2025-12-26}
}

@article{scholesExcitonSpinRelaxation2006,
  title = {Exciton Spin Relaxation in Quantum Dots Measured Using Ultrafast Transient Polarization Grating Spectroscopy},
  author = {Scholes, Gregory D. and Kim, Jeongho and Wong, Cathy Y.},
  year = {2006},
  journal = {Phys. Rev. B},
  volume = {73},
  number = {19},
  pages = {195325},
  doi = {10.1103/PhysRevB.73.195325}
}

@article{scholesSelectionRulesProbing2004,
  title = {Selection Rules for Probing Biexcitons and Electron Spin Transitions in Isotropic Quantum Dot Ensembles},
  author = {Scholes, Gregory D.},
  year = 2004,
  journal = {J. Chem. Phys.},
  volume = {121},
  number = {20},
  pages = {10104--10110},
  issn = {0021-9606},
  doi = {10.1063/1.1808414}
}

@article{smithUltrafastElectronicDelocalization2011,
  title = {Ultrafast {{Electronic Delocalization}} in {{CdSe}}/{{CdS Quantum Rod Heterostructures}}},
  author = {Smith, E. Ryan and Luther, Joseph M. and Johnson, Justin C.},
  year = 2011,
  month = nov,
  journal = {Nano Lett.},
  volume = {11},
  number = {11},
  pages = {4923--4931},
  issn = {1530-6984},
  doi = {10.1021/nl202869z},
  urldate = {2026-12-02}
}

@article{tilluckVibronicExcitonsConical2021,
  title = {Vibronic {{Excitons}} and {{Conical Intersections}} in {{Semiconductor Quantum Dots}}},
  author = {Tilluck, Ryan W. and Mohan T. M., Nila and Hetherington, Caitlin V. and Leslie, Chase H. and Sil, Sourav and Frazier, Jared and Zhang, Mengliang and Levine, Benjamin G. and Van Patten, P. Gregory and Beck, Warren F.},
  year = 2021,
  month = oct,
  journal = {J. Phys. Chem. Lett.},
  volume = {12},
  number = {39},
  pages = {9677--9683},
  issn = {1948-7185},
  doi = {10.1021/acs.jpclett.1c02630},
  urldate = {2026-11-28}
}

@article{wangBeatingPhotonNumberSplittingAttack2005,
  title = {Beating the {{Photon-Number-Splitting Attack}} in {{Practical Quantum Cryptography}}},
  author = {Wang, Xiang-Bin},
  year = {2005},
  journal = {Phys. Rev. Lett.},
  volume = {94},
  number = {23},
  pages = {230503},
  doi = {10.1103/PhysRevLett.94.230503}
}

@article{wangQuantumDotLigand2026,
  title = {Quantum {{Dot Ligand Decomposition}} and {{Its Impact}} on {{Exciton Delocalization}}},
  author = {Wang, Honghao and Roberts, Sean T.},
  year = 2026,
  month = sep,
  journal = {J. Phys. Chem. C},
  volume = {130},
  number = {35},
  pages = {12452--12459},
  issn = {1932-7447},
  doi = {10.1021/acs.jpcc.6c04290},
  urldate = {2026-11-28}
}

@article{wuSpinDynamicsSemiconductors2010,
  title = {Spin Dynamics in Semiconductors},
  author = {Wu, M. W. and Jiang, J. H. and Weng, M. Q.},
  year = {2010},
  journal = {Phys. Rep.},
  volume = {493},
  number = {2},
  pages = {61--236},
  issn = {0370-1573},
  doi = {10.1016/j.physrep.2010.04.002}
}

@article{xiaElectronicStructuresZerodimensional1989,
  title = {Electronic Structures of Zero-Dimensional Quantum Wells},
  author = {Xia, Jian-Bai},
  year = 1989,
  month = oct,
  journal = {Phys. Rev. B},
  volume = {40},
  number = {12},
  pages = {8500--8507},
  publisher = {American Physical Society},
  doi = {10.1103/PhysRevB.40.8500},
  urldate = {2026-06-08}
}

@article{xiangElectronHoleSpin2020,
  title = {Electron and {{Hole Spin Relaxation}} in {{CdSe Colloidal Nanoplatelets}}},
  author = {Xiang, Dongmei and Li, Yulu and Wang, Lifeng and Ding, Tao and Wang, Junhui and Wu, Kaifeng},
  year = 2020,
  month = dec,
  journal = {J. Phys. Chem. Lett.},
  volume = {12},
  number = {1},
  pages = {86--93},
  issn = {1948-7185},
  doi = {10.1021/acs.jpclett.0c03257},
  urldate = {2026-08-06}
}

@article{xuHeterodyneDetectedTransient2001,
  title = {Heterodyne Detected Transient Grating Spectroscopy in Resonant and Non-Resonant Systems Using a Simplified Diffractive Optics Method},
  author = {Xu, Qing-Hua and Ma, Ying-Zhong and Fleming, Graham R.},
  year = {2001},
  journal = {Chem. Phys. Lett.},
  volume = {338},
  number = {4},
  pages = {254--262},
  issn = {0009-2614},
  doi = {10.1016/S0009-2614(01)00281-0}
}

@article{xuSecureQuantumKey2020,
  title = {Secure Quantum Key Distribution with Realistic Devices},
  author = {Xu, Feihu},
  year = 2020,
  journal = {Rev. Mod. Phys.},
  volume = {92},
  number = {2},
  pages = {025002},
  doi = {10.1103/RevModPhys.92.025002}
}

\end{document}